\documentclass[10pt,conference]{IEEEtran}

\newif\ifnotes\notesfalse

\usepackage[T1]{fontenc}
\usepackage{cite}
\usepackage{amsmath,amssymb}
\usepackage{graphicx}
\usepackage{booktabs}
\usepackage{array}
\usepackage{multirow}
\usepackage[table]{xcolor}
\usepackage[nosans]{goodtables} 
\usepackage{ragged2e}
\usepackage{xurl}
\usepackage{seqsplit}
\usepackage{xspace}

\usepackage{tikz}
\usepackage{fontawesome5}
\usetikzlibrary{arrows.meta,positioning,calc}
\definecolor{tintA}{HTML}{E8E6F6}
\definecolor{tintB}{HTML}{FCE9D8}
\newcommand{\ico}[2][1.05em]{\raisebox{-0.22em}{\includegraphics[height=#1]{images/icons/#2.pdf}}}

\ifnotes
  \newcommand{\ALVI}[1]{{\color{purple}\footnotesize[\textbf{Alvi:} #1]}}
  \newcommand{\ANTONIO}[1]{{\color{red}\footnotesize[\textbf{Antonio:} #1]}}
  \newcommand{\SAIMA}[1]{{\color{blue}\footnotesize[\textbf{Saima:} #1]}}
\else
  \newcommand{\ALVI}[1]{}
  \newcommand{\ANTONIO}[1]{}
  \newcommand{\SAIMA}[1]{}
\fi

\newcommand{\sys}{\textsc{InfoGain}}

\newcommand{\etal}{\emph{et~al.}\xspace}

\newcommand{\figref}[1]{Fig.~\ref{#1}\xspace}
\newcommand{\tabref}[1]{Table~\ref{#1}\xspace}
\newcommand{\rkpill}[1]{\href{https://serval-uni-lu.github.io/clarification-competition/}{\raisebox{0.1em}{\tikz[baseline=(n.base)]\node[rounded corners=1.4pt,fill=navy,text=white,inner xsep=1.5pt,inner ysep=1pt,font=\sffamily\bfseries\fontsize{6}{6}\selectfont](n){\##1};}}}
\newcommand{\rk}[1]{\,\rkpill{#1}}
\definecolor{limitred}{HTML}{B91C1C}
\DeclareRobustCommand{\xcross}{\tikz[baseline=-0.6ex]{\fill[limitred] (0,0) circle (0.42em); \draw[white,line width=0.85pt,line cap=round] (-0.18em,-0.18em)--(0.18em,0.18em) (-0.18em,0.18em)--(0.18em,-0.18em);}}
\newcommand{\TRQ}{TRQ}
\newcommand{\RBA}{RBA}
\newcommand{\GRB}{GRB}
\newcommand{\URB}{URB}
\newcommand{\BRB}{BRB}
\definecolor{slate}{HTML}{4F7391}
\definecolor{accentO}{HTML}{D9822B}
\definecolor{accentG}{HTML}{3E9276}
\definecolor{navy}{HTML}{2F4B6E}
\definecolor{panel}{HTML}{EEF2F6}
\definecolor{mGPT}{HTML}{10A37F}
\newcommand{\vlogo}[1]{\raisebox{-0.15em}{\includegraphics[height=0.9em]{images/logos/#1}}\,}
\newcommand{\gpt}{\mbox{\upshape\vlogo{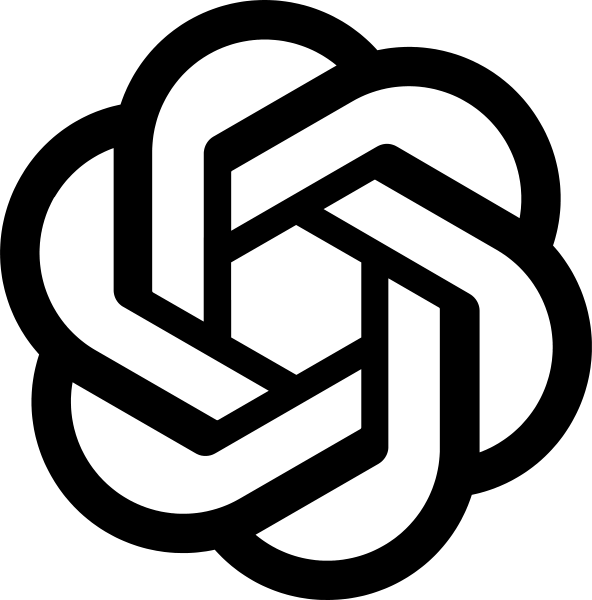}\texttt{GPT-4.1-}\textcolor{mGPT}{\texttt{mini}}}}
\newcommand{\gptluna}{\mbox{\upshape\vlogo{openai.png}\texttt{GPT-6-}\textcolor{mGPT}{\texttt{luna}}}}

\usepackage[hidelinks]{hyperref}
\hypersetup{pdftitle={Does One Question Suffice? Single-Turn Clarification for Underspecified Code Generation},
  pdfauthor={Md Zahidul Haque, Saima Afrin, Antonio Mastropaolo}}
\begin{document}
\bstctlcite{bstctl}

\title{Does One Question Suffice? Single-Turn Clarification for Underspecified Code Generation}

\author{\IEEEauthorblockN{Md Zahidul Haque, Saima Afrin, and Antonio Mastropaolo}
\IEEEauthorblockA{William \& Mary, Williamsburg, VA, USA\\
mhaque@wm.edu, safrin@wm.edu, amastropaolo@wm.edu}}

\maketitle

\begin{abstract}
A natural-language prompt can leave the behavior of a program open to interpretation. If a code model can ask the user one question to clarify that behavior, what should it ask?
In the Clarification Challenge at the 2027 International Conference on Software Engineering (ICSE), our initial system, \sys{}, asked a simulated user to choose between plausible behaviors. Failed tests and clarification exchanges showed that answering the question could leave a mistaken assumption in the code. Drawing on two other entries, we tried \emph{read-back}, describing the draft's behavior and inviting a correction.
On HumanEval-style validation tasks, one version combined revised coding instructions with read-back when the prompt supplied a function signature (name and parameters). In two paired comparisons with \gpt{}, it outscored the initial system by 11.25 and 8.51 points in turn-discounted success (TDS), which discounts passing solutions for each question asked.
The final system also used read-back without signatures and adapted calls to generated functions. It scored 78.07\% TDS on validation and 75.43\% on the organizers' hidden test, sixth among 17 ranked entries. It solved 44 of 121 validation tasks whose prompts omitted at least three requirements.
\end{abstract}

\section{Introduction}
A request to remove duplicates can leave the output order open. For \texttt{[2,1,2]}, keeping the first occurrence of each value gives \texttt{[2,1]}. Returning the distinct values in sorted order gives \texttt{[1,2]}. Both satisfy the request. Larbi \etal~\cite{larbi2025prompts} altered task descriptions from two Python benchmarks, HumanEval~\cite{chen2021humaneval} and Mostly Basic Python Problems (MBPP)~\cite{austin2021mbpp}. Adding ambiguity, omissions, or contradictions reduced the chance that a single generated program passed its tests (Pass@1) by 20 to 40 percentage points.

A code model can ask the user for clarification before it writes the final program. Asking whether order matters gives the user a precise choice, provided the model recognized that choice in the first place. Describing the proposed output lets the user question an assumption the model took for granted. A description that is too general gives the user little to correct.

Executing drafts gives the model evidence for that choice. CodeT~\cite{chen2023codet}, for example, ranks candidate programs using generated tests and agreement among their outputs. An input on which two drafts disagree exposes a decision about behavior. When every draft makes the same assumption, the user may be the first to question it.

We investigate this choice with \sys{}, which runs candidate programs on shared inputs. Its first version used differences between candidates to help formulate a question. The final version describes the behavior of its leading candidate, using an observed input and output when available, and invites the user to correct it. We call this strategy \emph{read-back}. The system then uses the reply to produce and select its final program.

In the ICSE~2027 Clarification Challenge~\cite{richter2026clarifysdk}, failures at one milestone guided the next. We compared versions on the same tasks to examine read-back and revised coding instructions. On HumanEval-style tasks, where most requests specified the function signature (name and parameters), two runs favored the version combining both changes. Fewer than half the validation tasks hiding at least three requirements passed. These failures leave open whether a requirement remained unclear or the model failed to implement what it learned.

\section{State of the Art}
A developer can describe the same computation in different words. A model that understands the requirement should preserve the intended behavior across those descriptions, even if it produces different implementations. Robustness studies test this expectation by changing the input while holding the intended task fixed. Clarification becomes relevant when the description itself leaves more than one behavior open. In that case, deciding what to implement can require information from the user.

\textbf{Robustness to changes in wording and context.} Mastropaolo \etal~\cite{mastropaolo2023robustness} studied GitHub Copilot on 892 Java methods. Manually paraphrasing the methods' documentation changed the recommended code for 408 methods (46\%). Of the 136 methods that passed under at least one wording, 38 passed under only one. For those methods, the wording determined whether the developer obtained a working implementation. ReCode~\cite{wang2023recode} extended this kind of evaluation to documentation strings, identifiers, syntax, and formatting on HumanEval and MBPP. The models studied were most sensitive to syntax changes. Afrin \etal~\cite{afrin2026multilingual} found that the effects of translating a prompt depended on both the model and the target programming language. For repository-level agents, Mahmud \etal~\cite{mahmud2026variants} changed the surrounding code while preserving its semantics. Issue-resolution rates fell by up to 6.7 percentage points, with significant declines in six of sixteen configurations.

\textbf{From robustness to clarification.} Omitting a requirement changes what a model can infer. A program can run successfully while violating an omitted requirement~\cite{larbi2025prompts}. HumanEvalComm~\cite{wu2025humanevalcomm} tests whether a model asks for clarification and delivers passing code. Its baseline, Okanagan, inspects a draft for possible misunderstandings. ClarifyGPT~\cite{mu2024clarifygpt} executes candidate programs and uses disagreements to generate targeted questions. In a study with ten participants, Mu \etal{} reported that GPT-4's Pass@1 on a manually verified subset of MBPP rose from 70.96\% to 80.80\% with this workflow. TiCoder~\cite{fakhoury2024ticoder} asks users to judge proposed tests. In a study of 15 programmers, participants using it were more likely to assess generated code correctly. Kobalczyk \etal~\cite{kobalczyk2025disambiguation} favor questions expected to reduce uncertainty among plausible solutions. A limitation of relying on disagreement is that several drafts may share the same wrong interpretation~\cite{richter2026collapse}.

In the Clarification Challenge~\cite{richter2026clarifysdk}, a model playing the user answers questions about the intended behavior. The organizers rank entries by turn-discounted success (TDS), which discounts passing programs for each question asked. Normalized discounted cumulative gain (nDCG) measures question quality and breaks ties. ContrastiveClarifier\rk{4}~\cite{contrastive2026entry} and CrossCheck\rk{7}~\cite{gated2026entry} inspired our use of read-back. Badges show hidden-test rank.

\section{Study Design}\label{sec:approach}
Failed tests, questions, replies, and returned code guided each revision. Our entry could ask at most one question per task. In a \emph{paired replay}, versions ran on the same tasks in the organizers' test runner, reusing outputs for unchanged model requests.

\begin{figure*}[t]
\centering
\includegraphics[width=.97\textwidth]{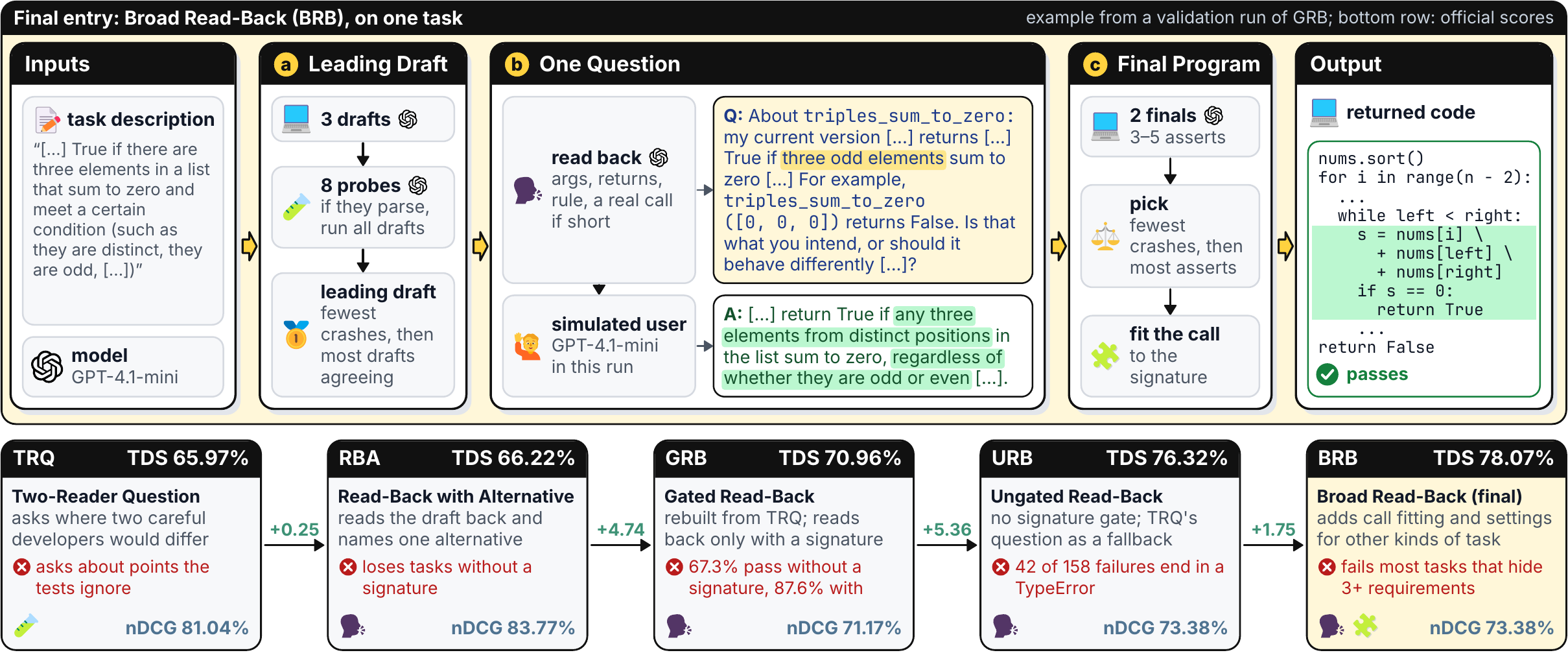}
\caption{The top row illustrates the final entry using a recorded exchange from Gated Read-Back. Amber marks the initial assumption and green marks the correction. The simulated user is \gpt{} on validation and \gptluna{} on the hidden test. Bottom: a probe-based question (\ico[0.95em]{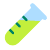}), a read-back (\ico[0.95em]{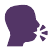}), call fitting (\ico[0.95em]{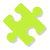}), and the limit the next version targets (\xcross).}
\label{fig:pipeline}
\end{figure*}

\subsection{How the Final System Clarifies a Task}\label{sec:method}
\textbf{Choose a draft (Fig.~\ref{fig:pipeline}(a)).} Broad Read-Back (\BRB{}) first tries to reconcile conflicting instructions if the signature is missing. It requests up to three drafts and eight model-generated inputs (\emph{probes}), then runs each draft on the usable probes (2\,s per call, 15\,s per isolated run). The draft with the fewest crashes leads, with ties favoring the most common output sequence. Up to three probes with the most disagreement among successful outputs (highest output entropy) guide the question. Following CrossCheck~\cite{gated2026entry}, drafts should handle inputs without assuming unstated preconditions.

\textbf{Ask the user (Fig.~\ref{fig:pipeline}(b)).} The model describes the draft's inputs, return value, and rule, then asks what should change. It can show an observed result, such as \texttt{False} for \texttt{[0,0,0]}. In the validation replay without a signature restriction, 576 of 753 read-backs included a call. A conflicting example may prompt its own question. If read-back fails, the model asks about a specific ambiguity.

\textbf{Use the reply (Fig.~\ref{fig:pipeline}(c)).} From an informative reply, the model generates up to two programs and three to five checks of the intended behavior (assertions). Fewer probe errors and more passing checks guide selection. If the reply settles nothing, it selects an original draft.

A wrapper adapts each call using only the supplied arguments and function signature (\emph{call fitting}). It can drop a redundant argument, infer a length from a list, pack or unpack arguments, and add a lower-case name. The organizers \href{https://github.com/serval-uni-lu/clarification-competition/issues/46}{allow but discourage} such wrappers and prohibit targeting the evaluator's rules for deciding correctness. Ours draws on ContrastiveClarifier, CrossCheck, and ForesightClarification~\cite{skywalker2026entry}.

\begin{table}[t]
\gtpinstart
\centering
\caption{Hidden-test \href{https://serval-uni-lu.github.io/clarification-competition/}{leaderboard}, top seven and strongest baseline (three-run means, \gptluna{} as user). Q gives the maximum questions per task. Fit marks entries that adapt calls to the generated function.}
\label{tab:main}
\renewcommand{\gtsize}{\scriptsize}\gtsetup
\newcommand{\ours}{\rowcolor{gtYellowTint}}
\newcommand{\yes}{\checkmark}
\newcommand{\no}{{\color{gtSoft}--}}
\setlength{\tabcolsep}{5.86pt}\renewcommand{\arraystretch}{1.02}
\resizebox{\columnwidth}{!}{%
\begin{tabular}{rl>{\columncolor{gtBlueTint}}rrrcc}
\gthead \gth{\#} & \gth{Entry} & \multicolumn{1}{r}{\gth{TDS}} & \gth{Pass@1} & \gth{nDCG} & \gth{Q} & \gth{fit} \\
1 & AssumptionDrivenClarification & 78.69\% & 81.94\% & 6.08\%  & 1 & \yes \\ \gthair
2 & StructuredClarifier & 77.86\% & 80.98\% & 21.52\% & 1 & \yes \\ \gthair
3 & ForesightClarification~\cite{skywalker2026entry}    & 77.15\% & 80.34\% & 5.30\%  & 1 & \yes \\ \gthair
4 & ContrastiveClarifier~\cite{contrastive2026entry}    & 76.83\% & 80.01\% & 3.77\%  & 1 & \yes \\ \gthair
5 & ZarutskiyClarifier~\cite{zarutskiy2026entry}        & 76.76\% & 79.94\% & 9.97\%  & 1 & \no  \\ \gthair
\ours 6 & InfoGain (ours, \BRB{})                       & 75.43\% & 78.55\% & 6.72\%  & 1 & \yes \\ \gthair
7 & CrossCheck~\cite{gated2026entry}                    & 75.30\% & 79.68\% & 16.11\% & 2 & \yes \\
\gtmid
-- & Okanagan~\cite{wu2025humanevalcomm} (baseline)    & 63.49\% & 65.61\% & 34.21\% & 1 & \no  \\
\gtbottom
\end{tabular}}
\end{table}

\subsection{How Failures Shaped the Five Milestones}\label{sec:evolution}
The questions below reconstruct our decisions from failures and run records (official validation scores in Fig.~\ref{fig:pipeline}, bottom).

\textbf{Which difference should the user resolve?} Two-Reader Question (\TRQ{}) asked about competing interpretations, using disagreements between drafts when available. It scored 65.97\%. Some answers settled a choice unrelated to the failure.

\textbf{Could the user spot a mistake in the draft?} Inspired by ContrastiveClarifier and CrossCheck, Read-Back with Alternative (\RBA{}) described the leading draft and offered one alternative. We also added coding rules and repair attempts. Its 66.22\% score ($+0.25$) missed our three-point target. We kept read-back, although local passes fell from 301 to 291 on 456 requests without signatures.

\textbf{When should the model ask how to call the function?} Gated Read-Back (\GRB{}) asked how to call the function when the request lacked a signature. Otherwise it described the draft and invited any correction. Rebuilding from \TRQ{} let us vary read-back and coding rules separately. TDS reached 70.96\% ($+4.74$). Locally, 87.6\% of tasks with signatures passed, compared with 67.3\% without.

\textbf{Would read-back also help without a signature?} Ungated Read-Back (\URB{}) tried it in both settings. Across 697 training tasks, \URB{} gained 5.65 points over a replay of \GRB{}'s final generation (95\% confidence interval [CI] $[3.32,8.34]$). All 55 wins and 14 losses for \URB{} came on the 381 requests without signatures ($+10.33$ points). The training user generally saw the original specification, so this gain may differ on validation. Validation TDS reached 76.32\% ($+5.36$).

\textbf{Could a different call make the same program pass?} In our \URB{} validation replay, 42 of 158 failures raised \texttt{TypeError}, suggesting possible argument mismatches. \BRB{} added call fitting and nine settings informed by validation failures. We consulted task categories in BigCodeBench~\cite{zhuo2025bigcodebench} and DS-1000~\cite{lai2023ds1000} without running either benchmark. The settings preserved the same 714 passes on 1{,}042 training tasks. Fitting raised the count to 750 on the programs used to select the wrapper. Of 630 other MBPP tasks, we excluded seven variants of the problem that informed the alternate name. Fitting raised passes from 309 to 334 of 623 ($+3.85$ points, CI $[0.92,7.55]$). Only the calls changed, so the gain measures call compatibility. The full submission reached 78.07\% validation TDS ($+1.75$).

\subsection{Evaluation Protocol}\label{sec:setting}
The challenge provides 7{,}961 training tasks and 770 validation prompts from 90 problems. Signatures appear in 314/350 HumanEval-style and 0/420 MBPP-style validation prompts. EvalPlus tests~\cite{liu2023evalplus} determine correctness on the public tasks, and new hidden-test problems use the organizers' tests~\cite{richter2026clarifysdk}.

We used \gpt{} for generation. On validation, the simulated user sees requirements withheld from the prompt (192 tasks hide none). On most training tasks it sees the original description. The organizers reported using \gptluna{} as the hidden-test user, with a different grading policy. TDS weights a passing program by $\log(10)/\log(10+t)$ after $t$ questions (0.960 after one). With one allowed question, the secondary metric nDCG is the proportion of tasks receiving the highest question grade.

We reran \TRQ{}, \RBA{}, and \GRB{} with the organizers' Docker image and scorer. Sampling temperature, which controls randomness, was 0.7 for generation and 0 for the user. Four MBPP prompts could not be uniquely matched within problems, leaving 766 task pairs. We estimated 95\% intervals for TDS differences by resampling whole problems with replacement 4{,}000 times. Exact McNemar tests compare paired pass/fail outcomes (\tabref{tab:paired}).

\section{Results and Discussion}\label{sec:results}\label{sec:sw}
\subsection{Competition Results}
Validation TDS rose from 65.97\% to 78.07\% (\figref{fig:pipeline}). On the hidden test, \BRB{} scored 75.43\%, sixth among 17 ranked entries (24 submissions, \tabref{tab:main}). Its lead over CrossCheck (0.13 points) was smaller than either standard deviation across runs (0.82 and 0.79). HumanEval-style tasks made up 90.5\% of the 1{,}414 hidden tasks and 45.5\% of validation tasks. The simulated user and the grading policy also changed.

Higher TDS tended to accompany lower question scores among ranked entries (nDCG, Spearman $\rho=-0.57$, exact $p=0.018$). Rank depended on TDS, and several entries shared designs.

\subsection{How the Question Shaped the Program}\label{sec:ourruns}
Across 350 validation variants of 30 HumanEval problems, \GRB{} beat \TRQ{} by 11.25 TDS points in its first run and 8.51 in its second. In the first comparison, 58 tasks passed only with \GRB{} and 17 only with \TRQ{}.

On HumanEval/40, one of the 58 wins, the prompt suggested that the three elements summing to zero might need to be odd (\figref{fig:pipeline}). \TRQ{} asked whether the values or their positions had to differ. The user said the positions. That question earned the highest grade, yet the code still checked only odd numbers. Three odd numbers cannot sum to zero, so it missed $1+(-2)+1=0$ in \texttt{[1,3,-2,1]}.

All three \GRB{} drafts returned \texttt{False} on seven probes and failed on the call without a list. The read-back explained that the draft rejected \texttt{[0,0,0]} because it checked only odd numbers. The user explicitly allowed even numbers from distinct positions, and the revised program passed. Both exchanges clarified that positions must be distinct. Describing the draft exposed the odd-only rule all three programs shared. Both positive examples in the prompt already contradicted it.

\begin{table}[t]
\gtpinstart
\centering
\caption{TDS difference ($\Delta$, first minus second) and 95\% CI. W/L counts wins and losses for the first listed run. $p$ is the exact McNemar $p$-value. HE denotes HumanEval. The last row compares a rerun with the first run of unchanged code.}
\label{tab:paired}
\renewcommand{\gtsize}{\scriptsize}\gtsetup
\newcommand{\ci}[1]{{\color{gtMute}#1}}
\setlength{\tabcolsep}{4.8pt}\renewcommand{\arraystretch}{1.02}
\resizebox{\columnwidth}{!}{%
\begin{tabular}{lr>{\columncolor{gtBlueTint}}rlrr}
\gthead \gth{Comparison} & \gth{Tasks} & \multicolumn{1}{r}{\gth{$\boldsymbol{\Delta}$}} & \gth{95\% CI} & \gth{W/L} & \gth{$\boldsymbol{p}$} \\
\GRB{}$-$\TRQ{}, validation HE              & 350 & $+$11.25 & \ci{[6.62, 15.73]}   & 58/17 & \textbf{\boldmath$<$0.001} \\ \gthair
\GRB{}$-$\TRQ{}, validation MBPP             & 416 & $+$0.69  & \ci{[$-$2.99, 4.39]} & 31/28 & 0.79     \\ \gthair
\GRB{}$-$\TRQ{}, training HE         & 286 & $+$11.08 & \ci{[5.39, 17.12]}   & 47/14 & \textbf{\boldmath$<$0.001} \\ \gthair
\URB{}$-$\GRB{}, training replay    & 697 & $+$5.65  & \ci{[3.32, 8.34]}    & 55/14 & \textbf{\boldmath$<$0.001} \\
\gtmid
\rowcolor{gtPaper} \GRB{} repeat, validation    & 766 & \cellcolor{gtPaper}$-$1.00 & \ci{[$-$3.61, 1.55]} & 47/55 & 0.49 \\
\gtbottom
\end{tabular}}
\end{table}

On 261 validation tasks with a signature and no recorded disagreement to guide the question, \GRB{} outscored \TRQ{} by 11.41 points (CI $[6.23,16.75]$). The comparison also changed the coding instructions. On 286 variants of 25 HumanEval training problems used to develop \TRQ{}, the gain was 11.08 points (10.44 on 138 variants rerun with both versions after an outage). Removing the coding rules lowered the score by 1.01 points (CI $[-3.28,5.20]$), leaving the contribution of wording alone uncertain.

On 416 MBPP-style validation tasks both versions asked how to call the function. Their 0.69-point gap leaves the value of read-back on MBPP open. Across all 766 paired tasks, \GRB{} gained 5.52 points (CI $[2.50,8.60]$).

\textbf{Limits of one answer.} In our run, \BRB{} passed 95.8\% of validation tasks with no hidden requirements, 90.2\% with one, and 80.7\% with two. This fell to 40.3\% with three and 37.3\% with four or more. With three or more requirements hidden, 47/121 passed locally and 44/121 in the organizers' run. In 140 of 179 reviewed \GRB{} failures, none of the five programs passed, ruling out a fix by candidate selection alone.

\section{Threats to Validity}\label{sec:validity}
We compared four early versions on 13 tasks we wrote. Validation failures, including competitors' runs, informed \GRB{} selection and \URB{} design. The organizers' \href{https://github.com/serval-uni-lu/clarification-competition/blob/main/CONTRIBUTING.md}{instructions} restrict evaluation to the released splits and prohibit tuning on validation instances. Validation scores describe development. Only the hidden test was held out. We reused programs to assess settings and select the wrapper.

Most comparisons use one pair of runs. With unchanged code, scores differed by 4.27 and 2.77 points on 382 tasks. Our intervals capture variation across problems and omit variation from fresh runs. Variants share source problems, so task-level McNemar tests can overstate precision. Most HumanEval-style tasks supply signatures, so their effects are hard to separate. We studied Python, one code model, and simulated users. Private execution logs and the code used for our local replays are unavailable.

\section{Conclusion}
On HumanEval/40, read-back let the user correct a rule all three drafts shared. On HumanEval-style tasks, read-back with revised coding instructions beat our initial system in both runs. Without signatures, read-back helped in a training replay where the user usually saw the original specification. With three or more hidden requirements, fewer than half the validation tasks passed. Which assumption to clarify first remains open.

\section*{Data Availability}
The \href{https://github.com/serval-uni-lu/clarification-competition/pull/12}{submission} records official scores. Our package links all five commits, including hidden-test version \texttt{51191e8}, and provides outputs, traces, labels, and analysis scripts.\footnote{\url{https://github.com/alvi75/infogain-icse27-replication}}

\section*{Team Contributions}\label{sec:team}
RankOne, from William \& Mary's Artificial Intelligence for Understandable and Responsible Automation in Software Engineering (AURA) Lab, met weekly and coordinated by chat. Md Zahidul Haque designed, implemented, and ran each version. Saima Afrin assisted Haque and reviewed the analysis and manuscript. Dr. Antonio Mastropaolo advised the team and suggested fitting calls for supplied signatures, handling missing arguments, and adding an alternate function name.

\bibliographystyle{IEEEtran}
\bibliography{main}

@IEEEtranBSTCTL{bstctl,
  CTLuse_forced_etal       = "yes",
  CTLmax_names_forced_etal = "3",
  CTLnames_show_etal       = "1"
}

@inproceedings{larbi2025prompts,
  title     = {When Prompts Go Wrong: Evaluating Code Model Robustness to Ambiguous, Contradictory, and Incomplete Task Descriptions},
  author    = {Larbi, Maya and Akli, Amal and Papadakis, Mike and Bouyousfi, Rihab and Cordy, Maxime and Sarro, Federica and Le Traon, Yves},
  booktitle = {Proc. IEEE/ACM Int. Conf. Softw. Eng. (ICSE)},
  pages     = {297--309},
  year      = {2026},
  doi       = {10.1145/3744916.3773186}
}

@article{richter2026clarifysdk,
  title   = {{ClarifySDK}: A Benchmark and Development Kit for Coding Assistants that Ask Questions},
  author  = {Richter, Cedric and Shakya, Joshana and Akli, Amal and Wu, Jie JW and Papadakis, Mike},
  journal = {arXiv:2612.04314},
  year    = {2026}
}

@article{richter2026collapse,
  title   = {Underspecification does not imply Incoherence: The Risks of Semantic Collapse in Coding Models},
  author  = {Richter, Cedric and Papadakis, Mike},
  journal = {arXiv:2607.01953},
  year    = {2026}
}

@article{wu2025humanevalcomm,
  title   = {{HumanEvalComm}: Benchmarking the Communication Competence of Code Generation for {LLMs} and {LLM} Agent},
  author  = {Wu, Jie JW and Fard, Fatemeh H.},
  journal = {ACM Trans. Softw. Eng. Methodol.},
  year    = {2025},
  note    = {arXiv:2406.00215}
}

@article{mu2024clarifygpt,
  title   = {{ClarifyGPT}: A Framework for Enhancing {LLM}-Based Code Generation via Requirements Clarification},
  author  = {Mu, Fangwen and Shi, Lin and Wang, Song and Yu, Zhuohao and Zhang, Binquan and Wang, Chenxue and Liu, Shichao and Wang, Qing},
  journal = {Proc. ACM Softw. Eng.},
  volume  = {1},
  number  = {FSE},
  pages   = {2332--2354},
  year    = {2024},
  doi     = {10.1145/3660810}
}

@inproceedings{kobalczyk2025disambiguation,
  title     = {Active Task Disambiguation with {LLMs}},
  author    = {Kobalczyk, Katarzyna and Astorga, Nicol{\'a}s and Liu, Tennison and van der Schaar, Mihaela},
  booktitle = {Proc. ICLR},
  year      = {2025},
  note      = {arXiv:2502.04485}
}

@inproceedings{chen2023codet,
  title     = {{CodeT}: Code Generation with Generated Tests},
  author    = {Chen, Bei and Zhang, Fengji and Nguyen, Anh and Zan, Daoguang and Lin, Zeqi and Lou, Jian-Guang and Chen, Weizhu},
  booktitle = {Proc. ICLR},
  year      = {2023}
}

@inproceedings{liu2023evalplus,
  title     = {Is Your Code Generated by {ChatGPT} Really Correct? {R}igorous Evaluation of Large Language Models for Code Generation},
  author    = {Liu, Jiawei and Xia, Chunqiu Steven and Wang, Yuyao and Zhang, Lingming},
  booktitle = {Proc. NeurIPS},
  year      = {2023}
}

@article{austin2021mbpp,
  title   = {Program Synthesis with Large Language Models},
  author  = {Austin, Jacob and Odena, Augustus and Nye, Maxwell and Bosma, Maarten and Michalewski, Henryk and Dohan, David and Jiang, Ellen and Cai, Carrie and Terry, Michael and Le, Quoc and Sutton, Charles},
  journal = {arXiv:2108.07732},
  year    = {2021}
}

@article{chen2021humaneval,
  title   = {Evaluating Large Language Models Trained on Code},
  author  = {Chen, Mark and others},
  journal = {arXiv:2107.03374},
  year    = {2021}
}

@misc{gated2026entry,
  author       = {Tounoussi, Khalid and Oukhay, Issam},
  title        = {{CrossCheckClarification}},
  howpublished = {\url{https://github.com/serval-uni-lu/clarification-competition/pull/4}},
  year         = {2026}
}

@misc{contrastive2026entry,
  author       = {{Dinh} and Le, Thi Thao and Le, Van-Hoang},
  title        = {{ContrastiveClarifier}},
  howpublished = {\url{https://github.com/serval-uni-lu/clarification-competition/pull/9}},
  year         = {2026}
}

@misc{zarutskiy2026entry,
  author       = {Zarutskiy, Semyon and Veselova, Veronica},
  title        = {{ZarutskiyClarifier}},
  howpublished = {\url{https://github.com/serval-uni-lu/clarification-competition/pull/24}},
  year         = {2026}
}

@inproceedings{zhuo2025bigcodebench,
  title     = {{BigCodeBench}: Benchmarking Code Generation with Diverse Function Calls and Complex Instructions},
  author    = {Zhuo, Terry Yue and Vu, Minh Chien and Chim, Jenny and Hu, Han and Yu, Wenhao and Widyasari, Ratnadira and Yusuf, Imam Nur Bani and Zhan, Haolan and He, Junda and Paul, Indraneil and others},
  booktitle = {Proc. ICLR},
  year      = {2025}
}

@inproceedings{lai2023ds1000,
  title     = {{DS-1000}: A Natural and Reliable Benchmark for Data Science Code Generation},
  author    = {Lai, Yuhang and Li, Chengxi and Wang, Yiming and Zhang, Tianyi and Zhong, Ruiqi and Zettlemoyer, Luke and Yih, Wen-tau and Fried, Daniel and Wang, Sida and Yu, Tao},
  booktitle = {Proc. ICML},
  year      = {2023}
}

@misc{skywalker2026entry,
  author       = {{SkyWalker}},
  title        = {{ForesightClarification}},
  howpublished = {\url{https://github.com/serval-uni-lu/clarification-competition/pull/19}},
  year         = {2026}
}

@inproceedings{mastropaolo2023robustness,
  author = {Mastropaolo, Antonio and Pascarella, Luca and Guglielmi, Emanuela and Ciniselli, Matteo and Scalabrino, Simone and Oliveto, Rocco and Bavota, Gabriele},
  title = {On the Robustness of Code Generation Techniques: An Empirical Study on {GitHub Copilot}},
  booktitle = {Proc. IEEE/ACM Int. Conf. Softw. Eng. (ICSE)},
  year = {2023}, pages = {2149--2160}, doi = {10.1109/ICSE48619.2023.00181}
}

@inproceedings{wang2023recode,
  author = {Wang, Shiqi and Li, Zheng and Qian, Haifeng and Yang, Chenghao and Wang, Zijian and Shang, Mingyue and Kumar, Varun and Tan, Samson and Ray, Baishakhi and Bhatia, Parminder and Nallapati, Ramesh and Ramanathan, Murali Krishna and Roth, Dan and Xiang, Bing},
  title = {{ReCode}: Robustness Evaluation of Code Generation Models},
  booktitle = {Proc. ACL}, year = {2023}, pages = {13818--13843}, doi = {10.18653/v1/2023.acl-long.773}
}

@article{afrin2026multilingual,
  author = {Afrin, Saima and Midolo, Alessandro and Escobar-Vel{\'a}squez, Camilo and Linares-V{\'a}squez, Mario and Ding, Weiyuan and Xu, Bowen and {Di Penta}, Massimiliano and Mastropaolo, Antonio},
  title = {Large Language Models for Code Generation from Multilingual Prompts: A Curated Benchmark and a Study on Code Quality},
  journal = {ACM Trans. Softw. Eng. Methodol.}, year = {2026}, note = {To appear. arXiv:2607.14816}
}

@article{mahmud2026variants,
  author = {Mahmud, Hasan Najib and Gupta, Shreya and Chaudhary, Isha and Enis, Nathaniel and Mangal, Ravi and Singh, Gagandeep and Pasareanu, Corina},
  title = {Programmable Distributions of Semantics-Preserving Variants for Evaluating Code Agents},
  journal = {arXiv:2608.18389v2}, year = {2026}
}

@article{fakhoury2024ticoder,
  author  = {Fakhoury, Sarah and Naik, Aaditya and Sakkas, Georgios and Chakraborty, Saikat and Lahiri, Shuvendu K.},
  title   = {{LLM}-Based Test-Driven Interactive Code Generation: User Study and Empirical Evaluation},
  journal = {IEEE Trans. Softw. Eng.},
  volume  = {50}, number = {9}, pages = {2254--2268}, year = {2024},
  doi     = {10.1109/TSE.2024.3428972}
}

\end{document}